\documentclass[11pt]{article}

\usepackage[margin=1in]{geometry}
\usepackage{amsmath, amssymb}
\usepackage{booktabs}
\usepackage[T1]{fontenc}
\usepackage{graphicx}
\usepackage[round]{natbib}
\usepackage{authblk}

\graphicspath{{figures/}}

\newcommand{\expit}{\operatorname{expit}}
\newcommand{\logit}{\operatorname{logit}}

\title{Bootstrap Pathologies in Clone-Censor-Weighting with Rare Events}

\author[1]{Arman Oganisian\thanks{E-mail: \texttt{arman\_oganisian@brown.edu}}}

\affil[1]{Department of Biostatistics, Brown University, Providence, RI, USA}

\date{}

\begin{document}

\maketitle

\begin{abstract}
Clone-censor weighting (CCW) is widely used to estimate the effects of treatment initiation strategies involving grace periods. In these analyses, confidence intervals are usually estimated using percentiles from a nonparametric bootstrap approximation of the effect estimator's sampling distribution. We show that, when outcome events are rare, percentile bootstrap intervals for a CCW difference in cumulative incidence can be unreliable. Using a minimal synthetic example and a series of simulation analyses, we elucidate why this is the case: the handful of subjects with events may have very large weights. Excluding such subjects from a bootstrap resample, or including them more than once, leads to bootstrap distributions that exhibit skewness and multimodality. Our overall message is that, when events are rare, bootstrap interval estimates from CCW analyses should be interpreted with caution and contextualized with statistics describing the observed event counts.
\end{abstract}

\section*{Introduction}

Clone-censor weighting (CCW) is a popular method of estimating causal effects of grace period initiation strategies of the form ``initiate drug 1 (or 2) within X months of time zero''
\citep{cain2010, hernan2016aje, hernan2016jce, hernan2018, gaber2024}. Briefly, each subject's person-time is copied (``cloned'') and ``assigned'' to each strategy under consideration. A clone is then artificially censored when its observed treatment trajectory deviates from the assigned strategy. The remaining person-times are then inverse-weighted by the probability of remaining consistent with the strategy to correct for selection bias induced by artificial censoring. A causal effect of two different strategies may then be estimated by contrasting the weighted cumulative incidence of the outcome at the end of follow-up across the clones assigned to those strategies. We will primarily deal with difference contrasts in what follows. The nonparametric bootstrap \citep{cain2010, maringe2020, petito2020} is commonly used to estimate confidence intervals for the difference in cumulative incidence because it accounts for sampling variability at all stages of the CCW analysis. However, when events are rare, bootstrap confidence intervals may not be reliable. In this paper, we illustrate this via a minimal synthetic example as a cautionary tale.

Outside of the CCW literature, interval estimation for probabilities and differences in probabilities when events are rare is a well-known and notoriously difficult problem. Standard intervals have erratic coverage, often far below the nominal level, when probabilities are near the boundary at zero \citep{brown2001, newcombe1998, agresti2000, fagerland2015, andrews2000}. The bootstrap cannot remedy the situation because it can only resample outcome trajectories that were actually observed in the original data. In the most extreme case, when zero events are observed within the uncensored person-time of all clones assigned to some strategy, the bootstrap will return a cumulative incidence estimate of zero in \textit{every} bootstrap resample. This yields a degenerate interval $[0,0]$ at every confidence level.

The situation is aggravated in CCW because the few patients who experience events may also have large weights, leading to bootstrap distributions that exhibit bimodality and skewness. Interval estimates calculated using the percentile method in such scenarios will not be valid: that is, they are not generated by a procedure that covers the true difference at the stated rate of, say, 95\%.

\section*{A Synthetic Example}

We consider a synthetic example of $n=500$ subjects. These data were simulated over a follow-up of twelve time points. All subjects begin untreated. Treatment initiation was simulated sequentially based on a single, time-fixed, continuous confounder that also impacts the hazard of the outcome at each time point. Details are provided in Appendix~\ref{app:dgp}. We compare two strategies, ``initiate drug~$s$ by interval $g = 4$ without initiating the other drug'' for $s \in \{1, 2\}$, over $K = 12$ time points with no natural censoring or competing events. Thus, a patient's clone assigned to strategy $s=1$ is artificially censored if the patient either initiates drug~2 within the grace period or goes four time points without initiating drug~1. Our goal is to estimate the difference in cumulative incidence at the end of follow-up (time point 12), denoted $\Psi$.

We implement CCW using logistic regressions to estimate the hazard of treatment initiation at each time. Using these probabilities, we compute (the inverse of) each clone's probability of remaining consistent with its assigned strategy up through each time point. Under each strategy $s$, we estimate the hazard of the outcome at each time using a H\'ajek inverse-weighted estimator. From these estimated hazards, we obtain the corresponding cumulative incidence estimate under strategy $s$. Repeating this for both strategies and taking the difference between $s=1$ and $s=2$ yields an estimate of $\Psi$, denoted $\hat \Psi$. The details are provided in Appendix~\ref{app:estimator}. The estimate with these data is $\hat\Psi = 0.074$, more than three times the true value of $\Psi = 0.022$.

\begin{figure}[t]
\centering
\includegraphics[width=\textwidth]{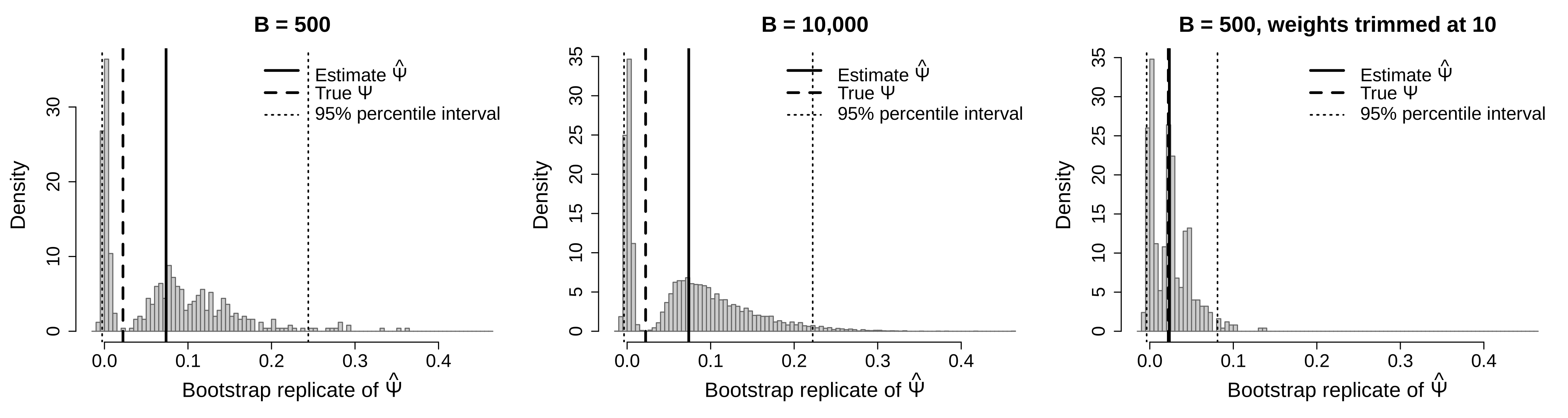}
\caption{Bootstrap distribution of $\hat\Psi$ in one simulated data set (setting~1 in Table~\ref{tab:settings}: $n = 500$, 4 expected strategy-1 events, hazard of initiating at the end of the grace period of 0.3; data set 13), from $B = 500$ (left) and $B = 10{,}000$ (middle) bootstrap replicates with untrimmed weights, and from the same 500 resamples with weights trimmed at 10 (right). Solid line: estimate $\hat\Psi = 0.074$; dashed line: true $\Psi = 0.022$; dotted lines: 95\% percentile interval. Of the four subjects with events, one ($L = -2.62$, who initiated drug~1 at the end of the grace period, $k = 4$) has weight 37.1 in the strategy-1 risk set; the other events have weights between 1.1 and 1.4. The replicates fall into two groups: resamples that omit this subject (about 37\%, close to $(1 - 1/n)^n = 0.368$) give $\hat\Psi$ near zero, and resamples that include it give the spread-out mode above 0.05. Increasing $B$ to 10{,}000 leaves the shape unchanged. Trimming caps this subject's weights at 10, which compresses the distribution (estimate 0.023, interval $(-0.004, 0.081)$) but leaves the spike from resamples that omit the subject.}
\label{fig:bootstrap}
\end{figure}

Figure~\ref{fig:bootstrap} (left) shows the bootstrap distribution of $\hat\Psi$ from $B = 500$ replicates. The 95\% percentile interval from this distribution is $(-0.003, 0.244)$. The distribution exhibits skewness and bimodality, with one mode near zero difference. At this point, we may suspect that the bootstrap has not converged. However, even with $B = 10{,}000$ (middle), the shape is unchanged and the interval is $(-0.004, 0.222)$. Indeed, the 2.5th and 97.5th percentiles have stabilized long before iteration $10{,}000$.

To see what is going on, consider that in these data there are three events within the uncensored person-time of the clones assigned to strategy~1 and two within that of the clones assigned to strategy~2. Four of these five clones have weights below 2 at the time of their event. The fifth, a strategy~1 clone of a subject who initiated drug~1 at the end of the grace period, has weight 37.05, 7\% of the total strategy~1 weight in its risk set. As a result, this subject's selection (or lack thereof) into a bootstrap resample is quite influential. Bootstrap resamples without this subject yield estimates of $\Psi$ near zero (between $-0.007$ and $0.012$). On the other hand, resamples with one copy give values near $\hat\Psi = 0.074$, and each further copy adds roughly another 0.07, leading to a long tail.

It is worth diving into why the end of the grace period produces large weights. CCW reweights the data to a population under an intervention $s=1$ that forces every subject still untreated at time 4 to initiate drug~1 at that time \citep{websterclark2024}. In this setting, 56\% of the target population starts drug~1 at time 4, yet only 5\% of subjects in the data set actually do. The large weights arise because these few subjects stand in for a large share of the population, and even fewer of them have events. That is, low rates of initiation at the end of the grace period create large weights---a familiar source of instability for weighted estimators \citep{kang2007, cole2008}. This amplifies the pathologies in the bootstrap distribution by spreading the two modes apart.

We see that weight trimming does not fully remedy the situation (Figure~\ref{fig:bootstrap}, right). With a trimming threshold of 10 (roughly the 95th percentile of the weights), there is still skewness and bimodality. Trimming can be even more aggressive (lower thresholds), but this comes at the cost of biasing the estimator, which can also lead to poor interval coverage.

\begin{figure}[t]
\centering
\includegraphics[width=\textwidth]{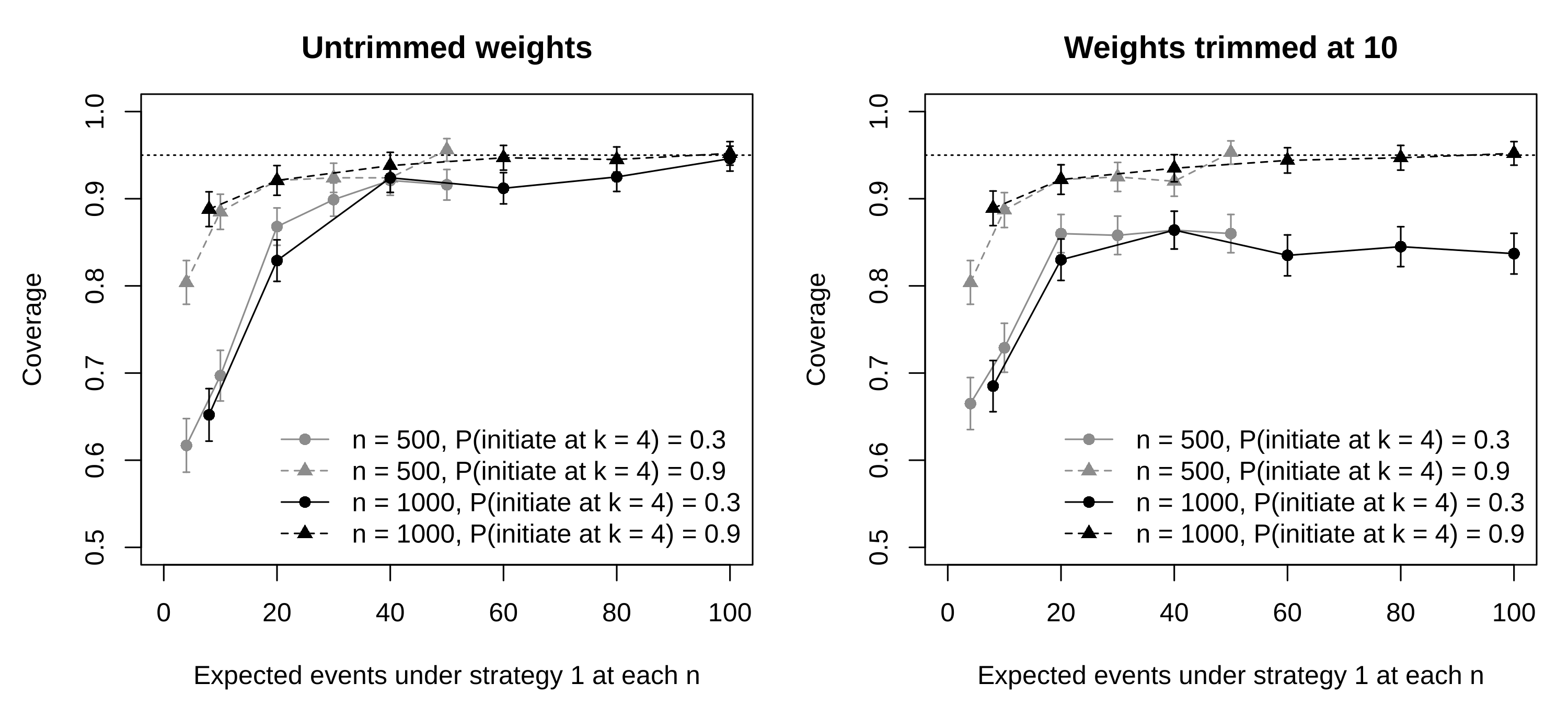}
\caption{Coverage of the 95\% percentile bootstrap interval for $\Psi$ against the expected number of strategy-1 events, with untrimmed weights (left) and weights trimmed at 10 (right). Grey: $n = 500$; black: $n = 1000$, with the same outcome parameters and $\Psi$ as $n = 500$ and hence twice the expected number of events. Circles and solid lines: hazard of initiating at the end of the grace period of $0.3$; triangles and dashed lines: hazard of $0.9$. Each point is based on 1000 simulated data sets; bars are $\pm 2$ Monte Carlo standard errors, and the dotted line marks the nominal 0.95 coverage level. At the same expected number of events, the curves for the two sample sizes nearly coincide: coverage is driven by the number of events and by the weights at the end of the grace period, not by $n$. Settings are listed in Table~\ref{tab:settings}.}
\label{fig:coverage}
\end{figure}

To assess the effect on coverage, Figure~\ref{fig:coverage} displays the results of a simulation study of coverage (y-axis) across 1000 simulated data sets in each of 12 settings, defined by the expected number of events and the hazard of initiation at the last time point of the grace period ($k=4$), each at two sample sizes (Table~\ref{tab:settings}). In the left panel, we see that with a total sample size of $n=500$ and a hazard of initiation at time 4 of 0.3, the bootstrap 95\% interval badly undercovers, at rates of 62\% and 70\% for expected event counts of 4 and 10 (grey curve, circles). Even with an expected event count of 50, coverage is only about 92\%.

Even doubling the overall sample size (black curves) still yields low coverage at low expected event counts. When the hazard of initiation at time 4 is higher, at 0.9 (triangles), coverage improves but remains below nominal when expected counts are fewer than about 60 (80--89\% with 10 or fewer expected events). Across settings, coverage is close to nominal only when there are many events. In the right panel of Figure~\ref{fig:coverage}, we present analogous results with weights trimmed at a fixed value of 10 (though there are many ad-hoc ways of trimming). Such trimming has no material impact when the initiation hazard is already high, at 0.9. However, when the initiation hazard is lower (0.3), more weights get trimmed. Of course, since trimming biases the estimator, it moves the interval off-center, leading again to poor coverage.

\section*{Discussion}

The bootstrap approximation works well when the sampling distribution of the estimator is smooth. With few events among heavily weighted clones, the bootstrap distribution is not smooth. Thus, we cannot guarantee that the percentile intervals will have close to their stated coverage. This synthetic example was deliberately simple: it contained a single continuous covariate, no natural censoring, and no competing events. Additional complexity may further worsen performance.

Common alternatives, such as asymptotic Wald intervals, are unlikely to solve these issues \citep{brown2001}. The Bayesian bootstrap \citep{rubin1981} avoids the discrete resampling of subjects that generates the bimodality in Figure~\ref{fig:bootstrap}. However, it may not fix the skewness. In the setting with four expected events and an initiation hazard of 0.3, the Bayesian bootstrap covered $\Psi$ in 62.4\% of 1000 simulated data sets, compared with 61.7\% for the nonparametric bootstrap. Like the frequentist bootstrap, the Bayesian bootstrap can only reweight outcome patterns actually observed in the original data.

Therefore, as general guidance, when events are rare, bootstrap interval estimates should be interpreted cautiously. At a minimum, analysts should contextualize findings by reporting the number of events among clones under each strategy, the number of clones that initiate treatment at the end of the grace period, and the weights of the clones with events.

\bibliographystyle{plainnat}
\bibliography{references}

\clearpage

\appendix

\section{Simulation data-generating process}
\label{app:dgp}

\paragraph{Notation.} Throughout these appendices, $1(\cdot)$ denotes the indicator function, $\logit(x) = \log\{x / (1 - x)\}$ and $\expit(x) = 1 / (1 + e^{-x})$ is its inverse, $N(0, 1)$ is the standard normal distribution, and $E_L[\cdot]$ denotes expectation over the marginal distribution of the normal covariate $L$.

\paragraph{Data.} Each simulated data set has $n$ subjects followed over discrete time points/intervals $k = 1, \dots, K$ with $K = 12$. Subject $i$ has a baseline confounder $L_i \sim N(0, 1)$, a treatment status $A_{ik} \in \{0, 1, 2\}$ at interval $k$ ($0$: not yet initiated; $1$: drug 1; $2$: drug 2), and an indicator $Y_{ik}$ of a terminal event by the end of interval $k$. $Y_{ik}$ is monotone, with $Y_{i0} = 0$, so a subject is alive (i.e. event-free) at the start of interval $k$ when $Y_{i,k-1} = 0$ and has the event (e.g. death) in interval $k$ when $Y_{i,k-1} = 0$ and $Y_{ik} = 1$. Treatment can be initiated only during the grace period $k \le g$, with $g = 4$. Initiation is monotone: once a drug is started it is neither stopped nor switched, and $A_{i0} = 0$. A subject
is followed until the event or the end of interval $K$; there is no natural censoring. Within an interval, treatment status is determined before the event: $A_{ik}$, then $Y_{ik}$. A subject contributes one record, or person-interval, for each interval at whose start it is alive. We drop the subscript $i$ below when it is not needed.

\paragraph{Simulating treatment initiation.} For $k \le g$, a subject alive at the start of
$k$ with $A_{k-1} = 0$ initiates one of the drugs with probability
\[
  p_{\text{any}}(k) = P(A_k \neq 0 \mid A_{k-1} = 0, Y_{k-1} = 0, L)
  = \expit(\gamma_0 + \gamma_g 1(k = g)),
\]
and an initiator chooses drug 1 with probability
\[
  p_1(L) = P(A_k = 1 \mid A_k \neq 0, A_{k-1} = 0, Y_{k-1} = 0, L)
  = \expit(\alpha_0 + \alpha_1 L).
\]
The hazards of initiating drug 1 and drug 2 at interval $k$ are therefore the product of initiating any drug, times the probability of initiating drug 1 (or 2) conditional on initiating:
\[
  h_1(k, L) = p_{\text{any}}(k)\, p_1(L), \qquad
  h_2(k, L) = p_{\text{any}}(k)\, (1 - p_1(L)).
\]
For $k > g$, $A_k = A_{k-1}$.

The parameter $\gamma_g$ shifts the log-odds of the discrete-time hazard of initiation at the last interval of the grace period. We set $\gamma_0 = \logit(0.3)$, so that $p_{\text{any}}(k) = 0.3$ for $k < g$, and $\gamma_g \in \{0, \logit(0.9) - \logit(0.3)\}$, so that $p_{\text{any}}(g) \in \{0.3, 0.9\}$. We set $\alpha_0 = 0$ and $\alpha_1 = 0.5$; the latter encodes the effect of $L$ on the probability of each treatment option given initiation.

We note that we could have equivalently simulated the above from a three-category multinomial logistic regression model, but it was useful to separate out timing of initiation $p_{\text{any}}$ from treatment option chosen at initiation, $p_1(L)$.

\paragraph{Simulating events.} A subject alive at the start of interval $k$ has the event in $k$ with probability
\[
  \mu(A_k, L) = P(Y_k = 1 \mid Y_{k-1} = 0, A_k, L)
  = \expit(\beta_0 + \beta_A 1(A_k = 1) + \beta_L L),
\]
so that drug 2 carries the event hazard of no treatment, $\mu(2, L) = \mu(0, L)$. We set $\beta_L = -1$: subjects with low $L$ are both less likely to choose drug 1 and more likely to have the event.

\paragraph{Strategies and estimand.} Strategy $s \in \{1, 2\}$ is ``initiate drug $s$ by interval $g$ without initiating the other drug''. Let $o = 3 - s$ denote the other drug. The clone-censor weights of Appendix~\ref{app:estimator} identify the version of strategy $s$ in which a subject still untreated at interval $k < g$ initiates drug $s$ with probability
\[
  r_s(k, L) = \frac{h_s(k, L)}{1 - h_o(k, L)},
\]
and remains untreated otherwise, and initiates drug $s$ at $k = g$ if still untreated; we set $r_s(g, L) = 1$. Under this strategy, the intended interval of initiation of drug $s$ has distribution
$q_s(t, L) = r_s(t, L) \prod_{j = 1}^{t - 1} \{1 - r_s(j, L)\}$, $t \le g$: the hazard of initiating at $t$ times the probability of not having initiated before $t$. Given $L$, this intended initiation time is independent of the event process; a subject who has the event before $t$ never initiates. The estimand is
\[
  \Psi = F_K^1 - F_K^2, \qquad F_K^s = P(Y_K^s = 1),
\]
the difference in the cumulative incidence of the event by interval $K$ under
the two strategies, where $Y_k^s$ is the indicator of an event by the end of
interval $k$ under strategy $s$. Each term of $\Psi$ is given by
\[
  F_K^s = E_L\Big[\sum_{t = 1}^{g} q_s(t, L)
  \big\{1 - \{1 - \mu(0, L)\}^{t - 1} \{1 - \mu(s, L)\}^{K - t + 1}\big\}\Big].
\]
We compute the true values using the above formula along with numerical integration over $L \sim N(0, 1)$ to compute the expectation.

\paragraph{Expected numbers of events.} The simulation settings in the manuscript are indexed by the expected number of events $e_s$ among the uncensored clones of strategy $s$ (cloning and censoring are defined in Appendix~\ref{app:estimator}) in a data set of $n = 500$ subjects (the events that enter the estimate of $F_K^s$): events while untreated at $k < g$, and events after initiating drug $s$ at $t \le g$. With $U(t, L) = \prod_{j = 1}^{t - 1} \{1 - h_1(j, L) - h_2(j, L)\}\{1 - \mu(0, L)\}$, the probability of being alive and untreated at the start of $t$,
\[
  e_s = n\, E_L\Big[\sum_{t = 1}^{g} U(t, L)\, h_s(t, L)
  \big\{1 - \{1 - \mu(s, L)\}^{K - t + 1}\big\}
  + \sum_{t = 1}^{g - 1} U(t, L) \{1 - h_1(t, L) - h_2(t, L)\}\, \mu(0, L)\Big].
\]
For each setting, $\beta_0$ is found numerically so that $e_2 = e_1 / 8$
($\beta_0$ alone determines $e_2$), and then $\beta_A$ so that $e_1$ takes its
target value, $e_1 \in \{4, 10, 20, 30, 40, 50\}$. Crossing the six values of
$e_1$ with the two values of $p_{\text{any}}(g)$ gives the 12 settings in
Table~\ref{tab:settings}. The runs with $n = 1000$ use the same $\beta_0$ and
$\beta_A$, and hence the same $F_K^1$, $F_K^2$ and $\Psi$, with expected numbers
of events $2 e_1$ and $2 e_2$.

\begin{table}[h!]
\centering
\caption{Simulation settings: expected strategy-1 events at $n = 500$
($e_1$), probability of initiating at the end of the grace period
($p_{\text{any}}(g)$), calibrated outcome parameters, and true cumulative
incidences and $\Psi$. In all settings $\gamma_0 = \logit(0.3)$,
$\alpha_0 = 0$, $\alpha_1 = 0.5$ and $\beta_L = -1$.}
\label{tab:settings}
\begin{tabular}{rrrrrrrr}
\toprule
Setting & $e_1$ & $p_{\text{any}}(g)$ & $\beta_0$ & $\beta_A$ & $F_K^1$ & $F_K^2$ & $\Psi$ \\
\midrule
1 & 4 & 0.3 & -9.2995 & 2.8110 & 0.0240 & 0.0018 & 0.0222 \\
5 & 10 & 0.3 & -8.3792 & 2.8497 & 0.0594 & 0.0045 & 0.0549 \\
6 & 20 & 0.3 & -7.6793 & 2.9139 & 0.1175 & 0.0090 & 0.1084 \\
7 & 30 & 0.3 & -7.2671 & 2.9786 & 0.1744 & 0.0135 & 0.1609 \\
8 & 40 & 0.3 & -6.9727 & 3.0446 & 0.2303 & 0.0181 & 0.2123 \\
2 & 50 & 0.3 & -6.7429 & 3.1127 & 0.2854 & 0.0226 & 0.2628 \\
\midrule
3 & 4 & 0.9 & -9.4582 & 2.7669 & 0.0197 & 0.0015 & 0.0182 \\
9 & 10 & 0.9 & -8.5382 & 2.7975 & 0.0489 & 0.0039 & 0.0450 \\
10 & 20 & 0.9 & -7.8389 & 2.8481 & 0.0966 & 0.0077 & 0.0889 \\
11 & 30 & 0.9 & -7.4273 & 2.8987 & 0.1435 & 0.0116 & 0.1319 \\
12 & 40 & 0.9 & -7.1336 & 2.9498 & 0.1895 & 0.0154 & 0.1741 \\
4 & 50 & 0.9 & -6.9044 & 3.0019 & 0.2349 & 0.0193 & 0.2155 \\
\bottomrule
\end{tabular}
\end{table}

\paragraph{Replications.} For each setting and each $n \in \{500, 1000\}$ we simulate 1000 data sets, each from its own seed. In each data set we compute $\hat\Psi$ with untrimmed weights and with weights trimmed at 10, and a 95\% percentile interval from $B = 500$ nonparametric bootstrap replicates (all defined in Appendix~\ref{app:estimator}). Coverage is the share of data sets whose interval contains $\Psi$.

\section{Weighted Hájek hazard estimator and cumulative incidence}
\label{app:estimator}

\paragraph{Cloning and censoring.} In clone-censor weighting (CCW), each
subject contributes one clone to each strategy $s \in \{1, 2\}$ of
Appendix~\ref{app:dgp}, with all of the subject's person-time.  For strategy $s$, let $o = 3 - s$ denote the other drug. The clone of strategy $s$ is artificially censored at the first interval at which the subject's treatment deviates from $s$:
\[
  C_k^s = 1\{(k \le g \text{ and } A_k = o) \text{ or } (k = g \text{ and } A_g = 0)\},
\]
that is, when the subject initiates the other drug during the grace period, or is still untreated after interval $g$. Censoring at interval $k$ occurs before the event in $k$.

\paragraph{Weight models.} On the person-intervals at risk of initiation ($A_{k-1} = 0$, $k \le g$) we fit two logistic regressions:
\[
  \logit P(A_k \neq 0 \mid k, L) = \theta_0 + \theta_g 1(k = g) + \theta_L L,
  \qquad
  \logit P(A_k = 1 \mid A_k \neq 0, L) = \eta_0 + \eta_1 L,
\]
the second among initiators only, giving $\hat p_{\text{any}}(k, L)$ and $\hat p_1(L)$. Both models are correctly specified: in the data-generating process, $(\theta_0, \theta_g, \theta_L) = (\gamma_0, \gamma_g, 0)$ and $(\eta_0, \eta_1) = (\alpha_0, \alpha_1)$. The estimated initiation hazards are $\hat h_1(k, L) = \hat p_{\text{any}}(k, L)\, \hat p_1(L)$ and $\hat h_2(k, L) = \hat p_{\text{any}}(k, L)\{1 - \hat p_1(L)\}$.

\paragraph{Weights.} For a clone of strategy $s$ uncensored at the start of interval $k$, the estimated probability of remaining uncensored at $k$ is
\[
  \hat\pi_k^s =
  \begin{cases}
    1 - \hat h_o(k, L) & \text{if } k < g \text{ and } A_{k-1} = 0, \\
    \hat h_s(g, L) & \text{if } k = g \text{ and } A_{k-1} = 0, \\
    1 & \text{otherwise (drug } s \text{ already initiated, or } k > g).
  \end{cases}
\]
Before interval $g$, both initiating drug $s$ and remaining untreated keep the clone uncensored, so only initiation of the other drug enters $\hat\pi_k^s$; at interval $g$, initiating drug $s$ is the only way to remain uncensored. The clone's weight at interval $k$ is
\[
  W_k^s = \frac{ \prod_{j=1}^k (1 - C_j^s)}{\prod_{j = 1}^{k} \hat\pi_j^s},
\]
which is constant after interval $g$. A clone that initiates drug $s$ at interval $t$ has, from $t$ on, the weight
\[
  W_k^s = \prod_{j = 1}^{t} \frac{1}{1 - \hat h_o(j, L)} \quad (t < g),
  \qquad
  W_k^s = \prod_{j = 1}^{g - 1} \frac{1}{1 - \hat h_o(j, L)}
          \cdot \frac{1}{\hat h_s(g, L)} \quad (t = g).
\]
The first is close to 1; the second is large when initiation at the end of the grace period is uncommon. Trimmed estimates replace $W_k^s$ by $\min(W_k^s, 10)$.

\paragraph{Hájek hazard estimator.} The weighted risk set of strategy $s$ at interval $k$ consists of the subjects alive at the start of $k$ ($Y_{i,k-1} = 0$); clones censored by $k$ have $W_{ik}^s = 0$ and so do not contribute. Among subjects alive at the start of $k$, $Y_{ik} = 1$ exactly when subject $i$ has the event in interval $k$. The discrete-time hazard of the event under strategy $s$ is estimated by the weighted proportion of events in this risk set,
\[
  \hat\lambda_k^s = \frac{\sum_{i = 1}^n (1 - Y_{i,k-1})\, W_{ik}^s\, Y_{ik}}
                         {\sum_{i = 1}^n (1 - Y_{i,k-1})\, W_{ik}^s},
  \qquad k = 1, \dots, K.
\]
The weights are normalized within each risk set (the Hájek form), so multiplying all weights at interval $k$ by the same constant leaves $\hat\lambda_k^s$ unchanged. For this unadjusted hazard estimator, a valid stabilizing numerator can depend only on $k$ (and $s$), not on a clone's treatment history: a history-dependent numerator would require the hazard to be modeled conditional on that history. Any numerator that depends only on $k$ is a common constant within the risk set at $k$ and cancels, so stabilized and unstabilized weights give the same $\hat\lambda_k^s$. This is why we do not explore stabilized weighting in the main text.

\paragraph{Cumulative incidence and $\hat\Psi$.} The cumulative incidence by
interval $K$ under strategy $s$ is the complement of the product of the
estimated conditional survival probabilities,
\[
  \hat F_K^s = 1 - \prod_{k = 1}^{K} \big(1 - \hat\lambda_k^s\big),
  \qquad
  \hat\Psi = \hat F_K^1 - \hat F_K^2.
\]

\paragraph{Bootstrap.} A bootstrap replicate resamples $n$ subjects with replacement, keeping all person-intervals of each drawn subject (a subject drawn twice contributes two separate clones per strategy, with distinct identifiers), refits both weight models, recomputes the weights (and their trimmed versions), and recomputes $\hat\Psi$. The 95\% percentile interval is formed from the 2.5th and 97.5th percentiles of $B = 500$ replicates in each simulation run.

\end{document}